\documentclass{aa}

\let\oldAA\AA
\renewcommand{\AA}{\text{\normalfont\oldAA}}
\usepackage{slantsc}
\usepackage{ulem}
\usepackage{scalerel}
\usepackage{amsmath}

\usepackage{graphicx}
\usepackage{txfonts}
\usepackage{lipsum}
\usepackage{subcaption}        
\usepackage{lscape}            
\usepackage{placeins}          

\usepackage{float}
\usepackage{booktabs}
\usepackage[flushleft]{threeparttable}
\usepackage{CJK}
\usepackage{CJK}
\usepackage{soul}
\soulregister{\citet}{7}
\soulregister{\citep}{7}
\soulregister{\ref}{7}
\soulregister{\cite}{7}
\usepackage{xcolor}
\usepackage{orcidlink}

\makeatletter
\renewcommand{\corrauth}[1]{%
  \thanks{e-mail: #1}%
}
\makeatother

\begin{document}
\begin{CJK*}{UTF8}{gbsn}

   \title{Unexpected angular momentum distributions in nearby disc galaxies}

   \author{Jiantong Cui\inst{1,2,3}\corrauth{cuijiantong325@gmail.com}\orcidlink{0009-0002-5336-5962}      
        \and Filippo Fraternali\inst{1}\orcidlink{0000-0002-0447-3230}
        \and Pavel E. Mancera Pi\~na\inst{4,5}\orcidlink{0000-0001-5175-939X}
        \and Qiusheng Gu\inst{2,3}\orcidlink{0000-0002-3890-3729}
        \and  Anna F. Esselink\inst{1}\orcidlink{0009-0002-4787-2773}
        \and Yi He\inst{1}\orcidlink{0009-0000-1980-2247}
        }

   \institute{Kapteyn Astronomical Institute, University of Groningen, Landleven 12, 9747 AD Groningen, The Netherlands
   \and School of Astronomy and Space Science, Nanjing University, Nanjing 210093, China
   \and Key Laboratory of Modern Astronomy and Astrophysics (Nanjing University), Ministry of Education, Nanjing 210093, China
   \and Leiden Observatory, Leiden University, P.O. Box 9513, 2300 RA, Leiden, The Netherlands
   \and Department of Physics and Astronomy, Ghent University, Proeftuinstraat 86 N3, B-9000 Ghent, Belgium}

   \date{Received September 30, 20XX}

  \abstract
   {} 
   {The angular momentum distribution (AMD) is a fundamental determinant of the formation and structural evolution of disc galaxies. If baryons acquire angular momentum through tidal torques alongside their dark matter halos and conserve it during collapse, discs are expected to inherit the halo AMD. Observed discs, however, often exhibit a deficit of low-specific-angular-momentum (low-$j$) material relative to this prediction, but studies so far have mainly focused on low-mass systems. In this work, we aim to investigate whether this distribution is universal across the general population of disc galaxies.} 
   {We utilised 3.6 $\mu$m photometry and H\,\textsc{i} data from 105 disc galaxies in the SPARC database to derive the AMD of disc baryonic components and compared it with the predicted AMD of dark matter halos. We validated our approach using a subsample from the CALIFA survey.}
   {Our results reveal a diverse range of AMD profiles. While 66 galaxies exhibit a low-$j$ deficit relative to the dark matter AMD, consistent with previous studies, the remaining 39 galaxies show baryonic AMDs that either closely follow the dark matter AMD or exhibit a low-$j$ excess. Low-mass galaxies typically exhibit a deficit of low-$j$ material, potentially consistent with efficient stellar feedback selectively expelling low-$j$ gas from the galactic centre or, more likely, redistribution of angular momentum by galactic fountain. Conversely, high-mass galaxies tend to have a profile similar to the dark matter AMD or a surplus of low-$j$ material, suggesting that ejective feedback may play a less prominent role than in low-$j$ deficient galaxies, while the accretion of low-$j$ gas from the inner circumgalactic medium may be more important. We conclude that the AMD of baryonic discs is not universal and it is likely shaped by the interplay between feedback and accretion.}
   {}


   \maketitle
   \nolinenumbers

\section{Introduction} \label{sec:intro}
The angular momentum of a galaxy plays a pivotal role throughout its formation and evolution, governing processes from the initial assembly to the final morphological determination \citep[e.g.][]{Fall_1980,Dalcanton_1997, Mo_1998,Romanowsky_2012,Cortese_2016,ManceraPina_2021a,Elson_2024}. The relationship between the angular momentum of galaxies and their host dark matter halos has been extensively studied, but it is not completely understood.
During the protogalactic stage, both baryons and dark matter acquire angular momentum through tidal torques exerted by surrounding large-scale structures, a process that persists until the turn-around point \citep[e.g.][]{Doroshkevich_1970}. Given that they are subjected to the same tidal torques, it is theoretically expected that baryons and dark matter initially share identical specific angular momentum and angular momentum distributions (AMDs). 
The AMD is defined as the amount of mass, $M$, in a system per unit specific angular momentum, $j$, as follows: 
\begin{equation}
\psi(j) \equiv \frac{\mathrm{d} M}{\mathrm{~d} j} .
\end{equation}
Indeed, numerical simulations have demonstrated that the AMDs of hot gas and dark matter halos exhibit remarkably similar profiles \citep[e.g.][]{vandenBosch_2002}. 

Under the current galaxy formation framework, galaxies form via the hierarchical assembly of dark matter halos and the subsequent cooling of baryonic matter \citep[e.g.][]{Fall_1980,Mo_1998}.
Cosmological models predict that Milky Way (MW)-like disc galaxies are each embedded within a hot ($T \sim 10^6$ K), extended corona that reaches out to radii comparable to the virial radius \citep[e.g.][]{Fukugita_2006,Gronnow_2024}, which has been confirmed by recent X-ray observations \citep[e.g.][]{Zhang_2024}. 
On the other hand, MW-like galaxies are found to exhibit continuous star formation, with nearly constant star formation rates and gas content \citep[e.g.][]{Aumer_2009,Fraternali_2012,Bauermeister_2010}, demanding a continuous supply of metal-poor gas from the circumgalactic medium (CGM). Consequently, if the disc forms out of accreted gas that has an identical AMD to the hot gas reservoir, its AMD should theoretically mirror the shape of the host dark matter halo's AMD. This paradigm has been found in contrast with observational results \citep{vandenBosch_2001,Cimatti_2019} and the severity of this contrast is what we explore in this paper. 

Two fundamental properties of the galactic angular momentum are its total specific angular momentum and its AMD. The total specific angular momentum of a galaxy is typically parametrised by the spin parameter $\lambda=\frac{J|E|^{1 / 2}}{G M^{5 / 2}}$, where $J$, $E$, and $M$ are the total angular momentum, total energy, and mass of the system, and $G$ is the gravitational constant \citep{Peebles_1969}. The spin parameters of dark matter halos, derived from cosmological N-body simulations, have been found to follow a log-normal distribution \citep[e.g.][]{Barnes_1987,Bullock_2001,vandenBosch_2001}. This behaviour is closely mirrored by the distribution of disc spin parameters \citep[e.g.][]{vandenBosch_2001}. The conservation of specific angular momentum during galaxy formation and evolution is commonly quantified by the retained fraction, defined as the ratio between the specific angular momentum of baryons and that of the dark matter halo, $f_{j, \rm bar} = j_{\rm bar} / j_{\rm dm}$. Indeed, reproducing the observed scaling laws and size distributions of galaxies requires this ratio to be close to unity \citep[e.g.][]{Dalcanton_1997,Mo_1998,Cimatti_2019}.  
However, it is difficult to understand how galactic discs can constitute only a small fraction of the total baryonic mass while globally possessing nearly all the available angular momentum in an inside-out formation scenario, since in $\Lambda$ cold dark matter (CDM) halos the mass distribution is more centrally concentrated than the angular momentum \citep[e.g.][]{Dutton_2012}. The total amount of baryons directly observed in galaxies is found to be about 20\% of the cosmological baryon fraction at most \citep[e.g.][]{Behroozi_2010,Moster_2013}, although recent rotation-curve decompositions suggest that massive star-forming spirals have converted nearly all their halo-associated baryons into stars \citep[e.g.][]{Posti_2018,DiTeodoro_2023,ManceraPina_2025}. Meanwhile, the dependence of the retained angular momentum fraction on galaxy properties remains unsettled \citep[e.g.][]{Dutton_2012,Posti_2018,Romeo_2023}, motivating the study of both the total specific angular momentum and the AMD.

High-resolution simulations show that the AMD of dark matter decreases monotonically with $j$, behaving either as a power law or exponentially \citep[e.g.][]{Bullock_2001,vandenBosch_2001,Sharma_2005}.
However, observations focusing on dwarf galaxies suggest a deficit of both low and high specific angular momentum in baryonic discs compared to theoretical dark matter predictions, which are expected to be the same as the AMD of the initial baryons \citep{vandenBosch_2001}. Likewise, simulations indicate that typical dark matter AMDs fail to produce discs with exponential density profiles \citep[][]{Bullock_2001,Sharma_2005}. These discrepancies together are known as the detailed angular momentum problem. This mismatch suggests that either the baryonic disc is formed via selective accretion, or that alternative mechanisms must modify the baryonic AMD during galaxy evolution \citep[e.g.][]{Cimatti_2019}. However, whether this result holds universally for the entire population of disc galaxies remains an open question, which we address in this work.

Notably, previous observational studies have predominantly focused on dwarf galaxies. To achieve a more comprehensive understanding of these distributions across a broader galaxy population, this work performs a statistical analysis of AMDs using a larger sample that spans a wider range of galactic properties. The structure of this paper is organised as follows: Section \ref{sec:data} details the sample selection criteria and the methodology for deriving the AMDs. In Section \ref{sec:result}, we present the statistical results and characterise the AMD profiles, exploring their correlations with various host galaxy properties. Section \ref{sec:discussions} provides a comparative analysis with previous literature and discusses the potential physical mechanisms underlying our findings. Finally, we summarise our primary conclusions in Section \ref{sec:summary}. Throughout this work, we adopt a flat $\Lambda$CDM cosmology with $\Omega_m = 0.3$, $\Omega_\Lambda = 0.7$, and $H_0 = 70$ km s$^{-1}$ Mpc$^{-1}$.

\section{Data and sample} \label{sec:data}
\subsection{Sample selection}
The total baryonic AMD of a galaxy is the aggregate of its stellar and gaseous contributions. Information on both the mass distribution and kinematics, provided by surface density profiles and rotation curves, is needed to calculate the AMDs.
Given that a significant fraction of the specific angular momentum $j$ resides at large disc radii, data with extended radial coverage are necessary to fully capture the kinematics of each galaxy. Furthermore, as motivated in Section \ref{sec:intro}, our analysis requires a sample that spans a broad range of the galaxy parameter space to capture the full diversity of galactic properties that could potentially influence the resulting AMDs.

To fulfil these requirements, we originally drew our sample from the \textit{Spitzer} Photometry and Accurate Rotation Curves (SPARC) database \citep{Lelli_2016}, which provides 3.6 $\mu$m Spitzer photometry and high-quality atomic hydrogen gas (H\,\textsc{i}) rotation curves for 175 late-type galaxies.
However, as SPARC does not include H\,\textsc{i} surface density profiles, we adopted the refined sample of 105 galaxies for which these profiles were compiled by \citet{ManceraPina_2021b} from the original sources or authors.
To account for helium content, the total gas mass was derived as 1.36 times the H\,\textsc{i} mass. Contributions from molecular and ionised gas were treated as negligible in this calculation, as the ionised gas mass within the discs is minimal and the molecular specific angular momentum is sub-dominant \citep[e.g.][]{Geesink_2025}.
Stellar surface density profiles and the corresponding bulge-disc decompositions were adopted from \citet{Lelli_2016}. Following \citet{Lelli_2016}, we assumed constant mass-to-light ratios of $\Upsilon_{\text{bulge}} = 0.7$ and $\Upsilon_{\text{disc}} = 0.5$ at $3.6~\mu\text{m}$. Those mass-to-light ratios agree with findings from stellar population models, spectral energy distribution (SED) fitting, and dynamical modelling \citep[e.g.][]{Posti_2018, Schombert_2022, Marasco_2025, ManceraPina_2025}.
The high-quality rotation curves for all galaxies were derived from H\,\textsc{i} interferometric observations using consistent tilted-ring modelling techniques \citep[e.g.][]{Begeman_1989,DiTeodoro_2015}, which enables homogeneity across the sample.
While SPARC is not volume-limited or statistically complete, it is representative of nearby disc galaxies. The sample spans five orders of magnitude in stellar mass ($\sim 10^7 \text{--} 10^{11}\ M_{\odot}$), over four orders of magnitude in gas masses ($\sim 10^7 \text{--} 10^{10}\ M_{\odot}$), and gas fractions ($f_{\rm gas} = M_{\rm gas}/M_{\rm baryon}$) ranging from $\sim$ $0.01$ to $0.9$.
This diversity enables a comprehensive study of AMD variations across different galaxy properties. 

\subsection{Rotation of the stellar component}
\label{data:ad}
\begin{figure*}
\centering
\includegraphics{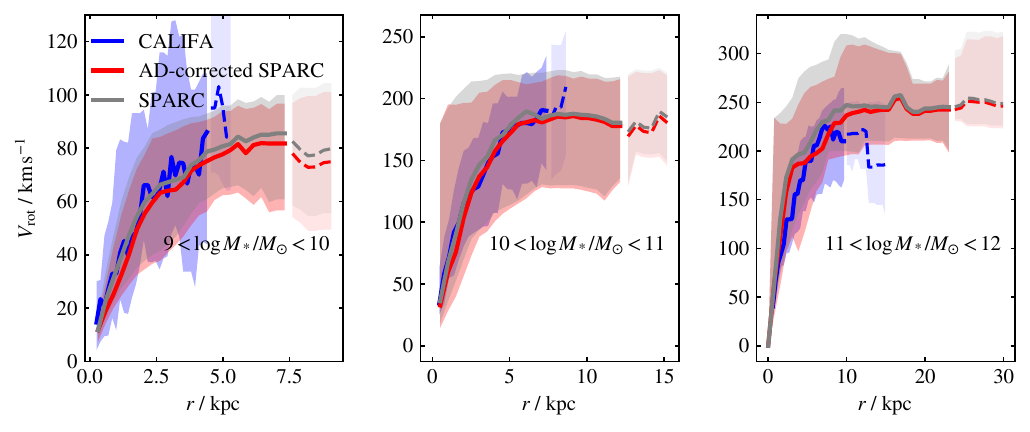}
\caption{Comparison between median stellar rotation curves of the asymmetric drift-corrected SPARC sample, uncorrected SPARC sample, and CALIFA galaxies across three stellar mass bins. The red, grey, and blue lines represent the asymmetric drift-corrected SPARC, uncorrected SPARC, and CALIFA median curves, respectively. The solid lines represent radial extents covered by more than 50\% of the samples, while dashed lines denote regions with at least 10\% coverage. Shaded regions indicate the $16\text{th}\text{--}84\text{th}$ percentile intervals. The CALIFA stellar rotation curves (blue lines) show excellent agreement with the asymmetric drift-corrected SPARC curves (red lines) in both profile shape and flat-top velocity. 
\label{fig:compare_rc}}
\end{figure*}
For a rotating disc, the specific angular momentum of material at a given radius $r$ is defined as $j(r) = r V_{\text{rot}}(r)$, where $V_{\text{rot}}(r)$ is the rotation velocity of either the gas or the stellar component at radius $r$. By mapping the surface density profile $\Sigma(r)$ onto the specific angular momentum space $j(r)$, which is divided into equally spaced bins of width $dj$, we can determine the mass $dM$ contained within each interval $dj$. This allows us to construct the AMD, which by definition is $dM/dj$. To calculate $j(r)$, the rotational velocities of both the gaseous ($V_{\text{gas}}$) and stellar ($V_*$) components are required. For the gas, we adopted the H\,\textsc{i} rotation curve as a direct measure of its rotational velocity. However, direct stellar kinematic observations are unavailable for our galaxies. 
While it is common to simplify this by assuming $V_* = V_{\text{gas}}$, such an assumption is generally invalid. Because the velocity dispersion of stars ($\sigma_*$) is significantly larger than that of the gas ($\sigma_{\text{gas}}$), the extra pressure support typically leads to $V_* < V_{\text{gas}}$. To account for this effect and accurately determine $V_*$, we followed the methodology of \citet{ManceraPina_2021b} and applied an asymmetric drift correction to the circular velocity. The stellar rotation velocity is given by
\begin{equation}V_{*}^2 = V_{\text{c}}^2 - V_{\text{AD} ,*}^2,\label{equ:vstellar}\end{equation}
where $V_c$ is the circular velocity of the galaxy, which can be equated to the gas rotation $V_{\text{gas}}$ since $\sigma_{\text{gas}}$ is sufficiently small, and $V_{\text{AD},*}$ represents the stellar asymmetric drift correction. For a galaxy with an exponential surface density profile, the correction term can be expressed as \citep[e.g.][]{Binney_2008,Noordermeer_2008}
\begin{equation}
V_{\mathrm{AD}, *}^2=\sigma_{*, \mathrm{R}}^2\left[\frac{R}{R_{\mathrm{d}}}-\frac{1}{2}\right]-R \frac{\mathrm{~d} \sigma_{*, \mathrm{R}}^2}{\mathrm{~d} R},
\label{equ:vad}
\end{equation}
where $R_{\mathrm{d}}$ is the scale length of the disc and $\sigma_{*, \mathrm{R}}$ is the radial component of the velocity dispersion. To derive $\sigma_{*, \mathrm{R}}$, we assumed an anisotropic velocity dispersion with $\sigma_{*, z}=\sigma_{*, \phi}=\sigma_{*, \mathrm{R}} / \sqrt{2}$.
Theoretical studies and observational evidence both indicate that stellar velocity dispersion typically follows an exponential profile \citep[e.g.][]{vanderKruit_1981, Bottema_1993, Martinsson_2013}, $\sigma_{*, z}=\sigma_{*, z_0} \exp \left(-R / 2 R_{\mathrm{d}}\right)$. In the absence of direct measurements for the central velocity dispersion $\sigma_{*, z_0}$ in our galaxies, we estimated it using the empirical scaling relation between $\sigma_{*, z_0}$ and $V_{\rm flat}$ found by \citet{ManceraPina_2021b}, 
\begin{equation}
\begin{split}
\frac{\sigma_{*, z_0}}{\mathrm{~km} \mathrm{~s}^{-1}} = & 9.7\left(\frac{V_{\mathrm{flat}}}{100 \mathrm{~km} \mathrm{~s}^{-1}}\right)^2 \\
& + 2.6\left(\frac{V_{\mathrm{flat}}}{100 \mathrm{~km} \mathrm{~s}^{-1}}\right) + 10.61 ,
\end{split}
\end{equation}
where $V_{\rm flat}$ is the circular velocity measured in the flat part of the H\,\textsc{i} rotation curve.
Furthermore, in accordance with observational evidence that stellar velocity dispersions rarely fall below $10~\text{km\,s}^{-1}$ \citep{Barat_2020}, we imposed a floor value of $10~\text{km\,s}^{-1}$ on our $\sigma_{*, \mathrm{R}}$ profile. 
Once the $\sigma_{*, \mathrm{R}}$ profile was established, we derived the asymmetric drift correction using Equations \ref{equ:vstellar} and \ref{equ:vad}. 
As shown in \citet{ManceraPina_2021b}, this correction is relatively minor for massive, rotation-dominated galaxies but becomes significant for low-mass systems where the stellar components are more pressure-supported.
We note that similar asymmetric drift prescriptions motivated by observed stellar velocity dispersion profiles \citep[e.g.][]{Mogotsi_2019} yield fully consistent results \citep{ManceraPina_2026}.

\subsection{Comparison with CALIFA rotation curves} \label{sec:califa}
Since stellar kinematic observations are not available for galaxies in our sample, we derived stellar rotation curves from gas kinematics by applying an asymmetric drift correction in Section \ref{data:ad}.  
To validate our methodology and underlying assumptions, we compared our results with stellar rotation curves directly calculated from spatially resolved stellar kinematic data.
Specifically, we utilised data from the Calar Alto Legacy Integral Field Area (CALIFA) survey, which comprises a statistically well-defined sample of approximately 600 local galaxies observed using integral field spectroscopy with the Calar Alto 3.5 m telescope \citep{Sanchez_2012}. The survey's spatial coverage extends to at least two effective radii ($2R_e$) of the galaxies, fulfilling our requirement for stellar rotation curves at large radii. The sample spans a redshift range of $0.005 < z < 0.03$. Spectra were obtained using two overlapping setups: V500 ($4300\text{--}7000$ $\AA$, $R \approx 850$) and V1200 ($3700\text{--}5000$ $\AA$, $R \approx 1650$ at $4500$ $\AA$).
The stellar kinematics and stellar population properties were extracted from the PyCASSO value-added catalogue \citep{deAmorim_2017}. This catalogue employs the STARLIGHT spectral synthesis code \citep{CidFernandes_2005} with the CBe \citep{Coelho_2007} single stellar population (SSP) models as a base set. It comprises 445 galaxies from the CALIFA Data Release 3 with COMBO data (available in both V500 and V1200 setups). The morphological classifications of CALIFA galaxies were adopted from \citet{Walcher_2014}, and we restricted our analysis to late-type galaxies to ensure consistency with the SPARC sample.

Kinematic models for our galaxies were constructed using $^{3\mathrm{D}}$\textsc{barolo} \citep{DiTeodoro_2015}. We employed the {\tt 2DFIT} task to fit tilted-ring models to the kinematic maps, determining the rotation velocity ($V_\mathrm{rot}$). The inclination ($i$) and position angle (PA) were fixed to values derived from photometric decompositions \citep{Mendez-Abreu_2017}.
To evaluate the reliability of our asymmetric drift correction, we divided both CALIFA and asymmetric drift-corrected SPARC samples into three stellar mass bins covering $9<\log M_*/ M_{\odot}<10$, $10<\log M_*/ M_{\odot}<11$, and $11<\log M_*/ M_{\odot}<12$. To ensure a consistent comparison, we matched the detailed stellar mass distributions of the two samples within each mass bin. Specifically, we divided each mass bin into finer sub-bins and randomly downsampled CALIFA galaxies until the fraction of galaxies in each sub-bin matched that of SPARC galaxies. We then compared the radial profiles of their rotation curves within the overlapping mass range. 

Figure \ref{fig:compare_rc} displays the median stellar rotation curves and their $16\text{th}\text{--}84\text{th}$ percentile intervals across three mass bins. Solid lines represent radial extents covered by more than 50\% of the sample, while dashed lines denote regions with at least 10\% coverage. The CALIFA stellar rotation curves show excellent agreement with the asymmetric drift-corrected SPARC curves in both shape and flat-top velocity. This consistency demonstrates that our asymmetric drift correction, despite its inherent assumptions, provides a robust approximation of the intrinsic stellar rotation.
In the low-mass bin ($9 < \log (M_* / M_{\odot}) < 10$), we observe a relatively large scatter in the CALIFA rotation curves. This is likely driven in part by the fact that the stellar Tully-Fisher relation exhibits significant scatter at the low-mass end \citep[e.g.][]{Simons_2015}. Nevertheless, within the uncertainties, the rotation curves of the CALIFA and asymmetric drift-corrected SPARC samples agree well with each other, demonstrating the validity of our adopted correction method. A more robust verification will require larger samples to achieve a better-matched stellar mass distribution within each bin, which we defer to future work.

\section{Results} \label{sec:result}
\subsection{AMD profiles} \label{sec:AMD profile}
Numerical simulations \citep{Bullock_2001} indicate that the normalised dark matter AMD follows the profile 
\begin{equation}
\tilde\psi(s)=\frac{\zeta \mu(\mu-1)}{(\zeta s+\mu-1)^2},
\label{equ:bullock}
\end{equation}
where $s=j / j_{\mathrm{tot}}$ is the normalised specific angular momentum, and 
\begin{equation}\zeta=j_{\mathrm{tot}}/j_{\max }=1-\mu\left[1-(\mu-1) \ln \left(\frac{\mu}{\mu-1}\right)\right],\label{equ:define_ratio}
\end{equation} with $j_{\mathrm{tot}}$ and $j_{\max }$ denoting the total and maximum specific angular momentum of the dark matter, respectively. 
\citet{Bullock_2001} demonstrated that the distribution of $\mu$ follows a Gaussian in $\log (\mu-1)$, with a mean of $-0.6$ and a standard deviation of 0.4. Since observational constraints on the dark matter AMD are unavailable for individual galaxies, we adopted the mean value $\langle\mu\rangle=1.25$, which is a conservative choice.  
Although this assumed form represents an average theoretical prediction, the specific choice of the dark matter profile does not alter our primary conclusions, as further detailed in Section \ref{sec:discussion2}. A comparison between baryonic and dark matter AMDs obtained by fitting the baryonic AMDs with this formula is shown in Section \ref{sec:discussion1}.

\begin{figure*}
\centering
\includegraphics{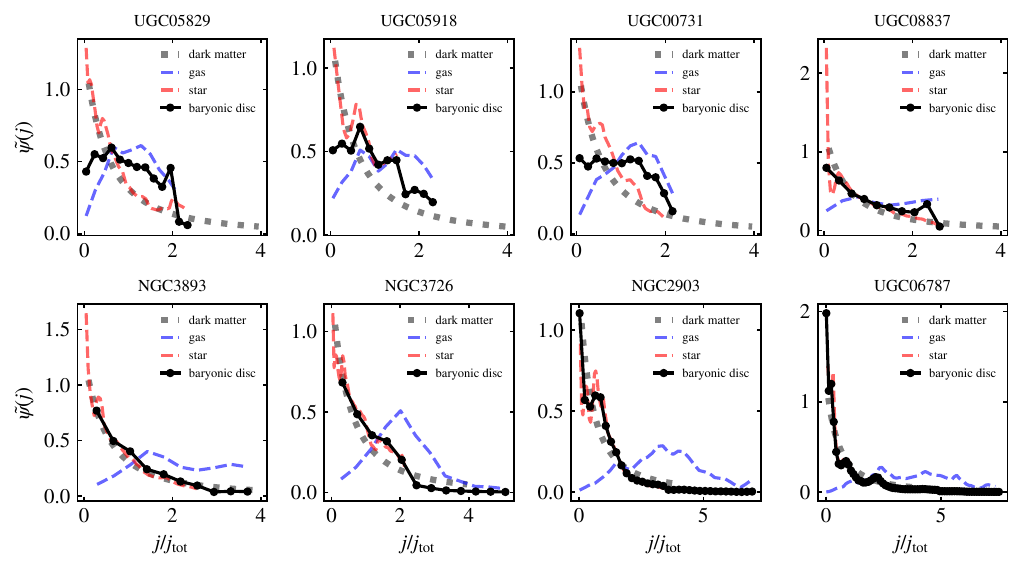}
\caption{Representative examples of normalised AMDs $\tilde{\psi}(j)$ for a subset of our galaxy sample. In each panel, the dashed blue and red lines represent the gaseous and stellar components, respectively. The solid black line with points denotes the total baryonic disc. For comparison, the theoretical dark matter AMD (assuming $\mu = 1.25$; see Equation \ref{equ:bullock}) is shown as a dashed grey line. All distributions were normalised by their total mass, and the specific angular momentum $j$ was scaled by the total specific angular momentum $j_{\mathrm{tot}}$ of the corresponding component. The top row illustrates galaxies with a mass deficit at low $j$ relative to the dark matter profile, while the bottom row displays galaxies that either closely follow the dark matter distribution or exhibit a mass excess at low $j$.
\label{fig:amd_example}}
\end{figure*}

Following the methodology detailed in Section \ref{sec:data}, we derived the AMDs for the baryonic discs, as well as their constituent gaseous and stellar components. Representative examples are illustrated in Figure \ref{fig:amd_example}, where the red and blue lines denote the stellar and gaseous components, respectively. The solid black line represents the baryonic disc, while the dashed grey line indicates the theoretical dark matter AMD predicted by Equation \ref{equ:bullock} with $\mu = 1.25$. 
Since our primary goal is to compare the shape of the AMDs, both the mass and specific angular momentum were normalised. Each AMD was normalised by its total mass such that the integral of the distribution is unity, while $j$ was normalised by the total specific angular momentum of the corresponding component. The total specific angular momentum of the individual dark matter halos is not observationally available, and therefore we assumed that the baryonic disc retains a specific angular momentum comparable to that of its host halo.
This assumption typically holds since the retained fraction of baryonic angular momentum  $f_{j, \rm bar}$ is generally close to unity \citep[also see][]{vandenBosch_2001}. Under the assumption that protogalactic baryons and dark matter share an identical initial AMD as predicted by the tidal torque theory, a disc formed through non-selective gas accretion should theoretically mirror the shape of the dark matter AMD profile. This holds provided that no subsequent exchange of angular momentum is driven by other physical mechanisms.

For the gaseous component, most galaxies in our sample manifest a deficit in both the lowest- and highest-$j$ regimes relative to the dark matter predictions,  with the angular momentum predominantly concentrated in the intermediate regime. This behaviour is consistent with the findings for gas-rich, low-mass galaxies in \citet{vandenBosch_2001}.
Conversely, the stellar component typically exhibits an opposite trend. For the majority of galaxies, the stellar AMD shows an excess at low $j$ and a systematic deficit at the high-$j$ end.

The total baryonic disc AMD reflects the combined contribution of the stellar and gaseous distributions. 
Our results reveal a diverse range of AMD shapes across the sample. Some galaxies, such as those shown in the top row of Figure \ref{fig:amd_example}, display a deficit at low $j$ and a lack of high-$j$ tails compared to dark matter as previously highlighted by \citet{vandenBosch_2001}. However, we also identify a distinct population whose AMDs either closely resemble the dark matter profile or display a mass excess at low $j$, as shown in the bottom row of Figure \ref{fig:amd_example}. Shapes of these kinds have been less emphasised in previous studies. To further characterise these diverse AMD profiles and investigate their correlations with global galaxy properties, we define a parameter to quantify the discrepancy between observed and theoretical AMDs in the following section.

\begin{figure*}
\centering
\includegraphics{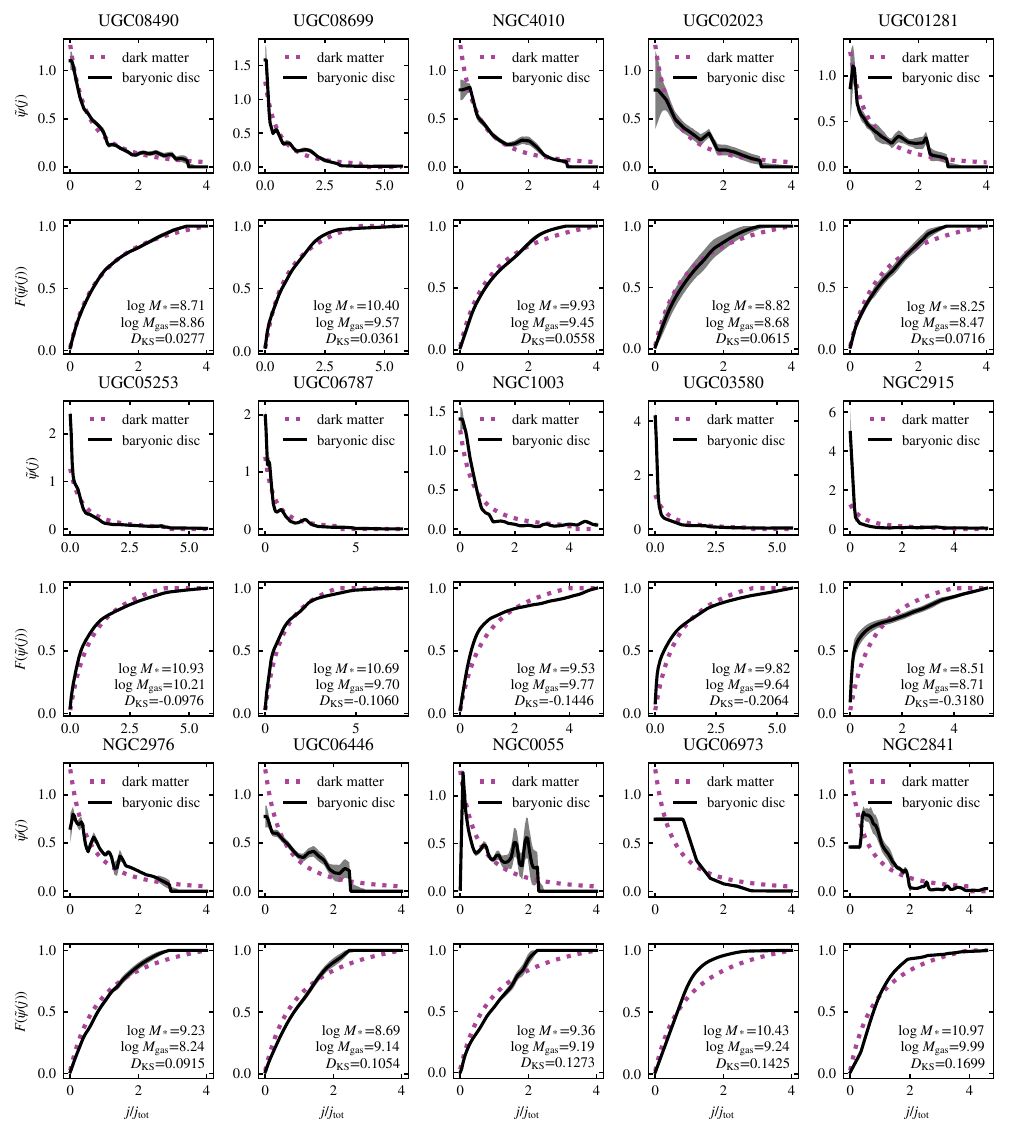}
\caption{Normalised AMD, $\tilde{\psi}(j)$, and cumulative AMD, $F(\tilde{\psi}(j))$, as functions of normalised specific angular momentum $j/j_{\rm tot}$ for galaxies in different categories. Odd-numbered rows display the normalised AMD, while even-numbered rows show the corresponding cumulative distributions. From top to bottom, representative examples are presented for galaxies classified as equal, low-$j$ excessive, and low-$j$ deficient, based on the signed K-S distance $D_{\rm KS}$. In each panel, solid black lines represent the observed distributions of the galactic baryonic discs, while dotted purple lines denote the theoretical predictions for the dark matter halos given by Equation \ref{equ:bullock} with $\mu=1.25$. Stellar mass ($M_\star$), gas mass ($M_{\rm gas}$), and the K-S distance ($D_{\rm KS}$) are labelled in each panel. Galaxies in the equal category exhibit baryonic AMDs closely resembling their dark matter counterparts, with $|D_{\rm KS}| < 0.08$. Both low-$j$ deficient and low-$j$ excessive categories have $|D_{\rm KS}| > 0.08$. Low-$j$ excessive galaxies show an AMD excess at low $j$, with their cumulative AMD reaching the 50\% cumulative fraction at a lower $j$ than the dark matter does. Conversely, for the low-$j$ deficient class with positive $D_{\rm KS}$, the AMD shows a deficit in the low-$j$ regime relative to the dark matter, and the cumulative AMD reaches its 50th percentile at a higher $j$ than the dark matter AMD does.
\label{fig:amd_examples}}
\end{figure*}

\subsection{Parameterisation of the AMD deviation} \label{sec:parameterize}

\begin{figure*}
\centering
\includegraphics{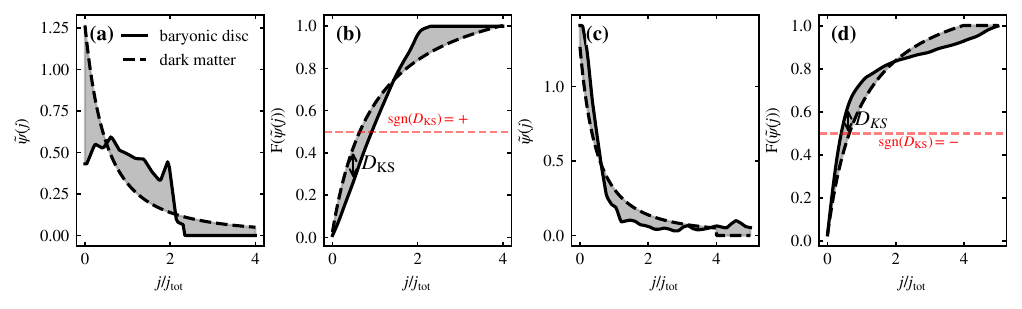}
\caption{Schematic illustration of the parameters used to quantify the discrepancies between disc and dark matter AMDs.
The AMDs of the baryonic disc and dark matter are shown by solid and dashed black lines, respectively.
\textbf{(a)} Differential AMDs, $\tilde{\psi}(j)$, as a function of the normalised specific angular momentum, $j/j_{\text{tot}}$. The shaded region represents the difference between the two distributions. 
\textbf{(b)} The corresponding cumulative AMDs, $F(\tilde{\psi}(j))$. The K-S distance, $D_{\rm KS}$, is indicated by the vertical double-arrow, representing the maximum absolute difference between the two cumulative AMDs. The horizontal red dashed line marks the 50\% fraction of cumulative AMD used to decide the sign of the parameters. \textbf{(c)} and \textbf{(d)} Same as panels (a) and (b), but for another case where the parameters have a negative sign.
\label{fig:devi_defination}}
\end{figure*}

We performed a comparative analysis between the observed AMDs and theoretical predictions to determine if their shapes align with each other, and identify specific regimes where the AMD is systematically enhanced or suppressed relative to expectations.
The Kolmogorov-Smirnov (K-S) distance $D_{\rm KS}$ is adopted as a measure of similarity between the cumulative baryonic AMDs and the theoretical dark matter profiles. The K-S distance determines whether two samples originate from the same distribution by measuring the maximum vertical distance between their cumulative distributions:
\begin{equation}
|D_{\rm K S}|=\max _j\left|F(\tilde\psi_{\rm D M})-F(\tilde\psi_{\rm d})\right|,
\label{equ:ks}
\end{equation}
where $F(\tilde\psi_{\rm D M})$ and $F(\tilde\psi_{\rm d})$ are the cumulative AMDs of dark matter and the baryonic disc, respectively.
We adopted a threshold of $|D_{\text{KS}}| = 0.08$ to distinguish between AMDs consistent with the dark matter profile and those exhibiting significant departures. The threshold is selected based on visual inspection to ensure a clear distinction among different AMD categories. We note that minor variations in this threshold value do not qualitatively alter our conclusions.
To further differentiate between AMDs that exhibit a mass excess at either low or high j, we introduced a signed K-S statistic based on the relative shift of the profiles, as illustrated in Figure \ref{fig:devi_defination}. A positive K-S distance ($D_{\text{KS}} > 0.08$) denotes the observed cumulative AMD reaches its 50\% at higher j relative to the theoretical dark matter model, suggesting a low-j mass deficit. Conversely, a negative deviation ($D_{\text{KS}} < -0.08$) denotes the 50\% mass fraction is reached at a lower j by the observed AMD, indicating a mass excess in the low-$j$ regime. 
Under the classification scheme, our sample is categorised into 31 `equal', 66 `low-$j$ deficient', and eight `low-$j$ excessive' galaxies. 

Figure \ref{fig:amd_examples} illustrates representative AMDs both in differential and cumulative form for these three categories. The solid black and dotted purple lines represent the observed galactic disc AMDs and the theoretical dark matter predictions, respectively. The shaded regions denote the 1$\sigma$ uncertainties in the baryonic disc AMDs, estimated via a Monte Carlo approach that accounts for errors in the observed rotation curves. Notably, the characteristic features of the disc AMDs remain statistically significant even when these uncertainties are considered. The total baryonic mass components and the signed K-S distance for each galaxy are labelled in the corresponding panels.
The top two rows of Figure \ref{fig:amd_examples} display example galaxies classified as equal. In these cases, the AMDs of the baryonic disc and of the dark matter halo exhibit a high degree of similarity in both their differential and cumulative forms. The differential AMDs intersect multiple times, indicating a close alignment across the entire angular momentum range.
The middle two rows present galaxies categorised as low-$j$ excessive. These galaxies exhibit a mass excess at the low-$j$ end, typically within the regime $j/j_{\rm tot} < 1$. This is reflected in the cumulative AMDs, where the disc profile rises more steeply than the dark matter profile at low $j$, reaching the 50\% mass fraction at a lower $j$ value.
Finally, galaxies categorised as low-$j$ deficient are shown in the bottom two rows. Characterised by a deficit of disc material in low-$j$ regimes, these systems exhibit a cumulative mass fraction that builds up more slowly than the dark matter prediction, such that the 50\% mass fraction is reached only at higher $j$ values.
Together, the newly discovered equal and low-$j$ excessive categories constitute nearly 40\% of our sample. The emergence of these distinct populations complements the previously known low-$j$ deficient cases, revealing a much broader diversity in the baryonic AMDs than previously recognised.

\subsection{AMDs and galactic properties}
\label{sec:result_prop}
As demonstrated in Section \ref{sec:parameterize}, the AMDs of baryonic discs exhibit notable diversity. In this section, we investigate whether this diversity correlates with other galactic properties, which might provide insights into the underlying physical drivers of AMD profiles. We compiled stellar masses, gas masses, disc effective radii, and bulge-disc decomposition data from \citet{Lelli_2016}. Galaxy colours were derived from near-ultraviolet (NUV) photometry provided by the Galaxy Evolution Explorer \citep[GALEX;][]{Martin_2005} and $g$- and $r$-band photometry from the Sloan Digital Sky Survey \citep[SDSS;][]{York_2000}, all retrieved through the NASA/IPAC Extragalactic Database \citep[NED;][]{Helou_1991}. Halo masses for our galaxies were obtained from \citet{Li_2019}, who derived them by fitting rotation curves with Navarro-Frenk-White (NFW) profiles \citep{Navarro_1996}, adopting the \(\Lambda\)CDM halo mass--concentration relation \citep{Dutton_2014}. We checked that the halo masses in \citet{Li_2019} are in agreement with more recent determinations that also account for the potential presence of cored dark matter halos \citep{ManceraPina_2025,ManceraPina_2026a}.

\begin{figure*}
\centering
\includegraphics{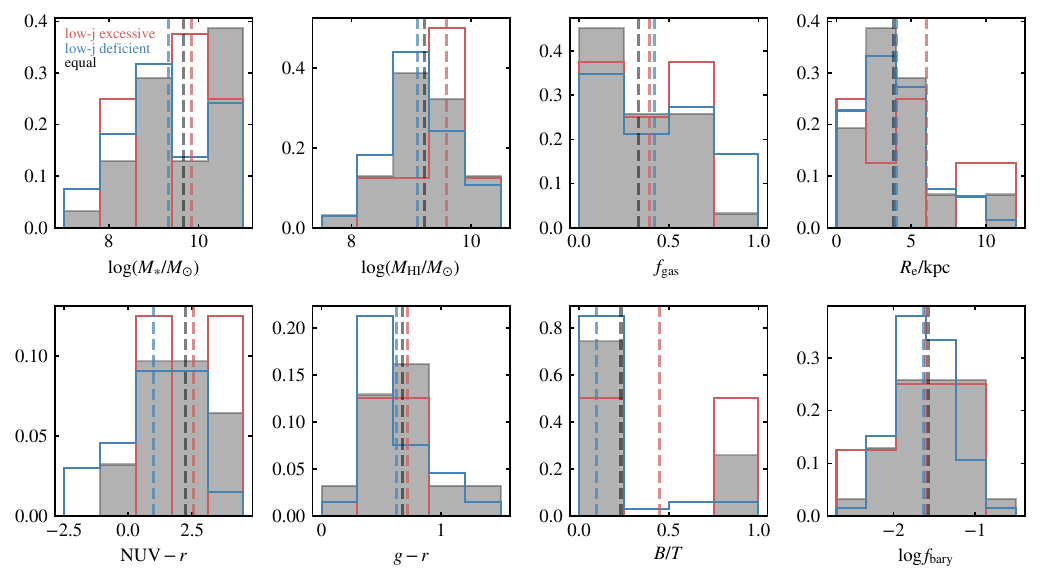}
\caption{Probability density distribution of global physical properties for galaxies classified by their AMD profiles. Galaxies with a low-$j$ excess are colour-coded by red, those with a low-$j$ deficit are represented by blue lines while the equal category is shown in grey shaded histograms.
From top left to bottom right, the panels show stellar mass ($\log M_*$), H\,\textsc{i} mass ($\log M_{\text{HI}}$), H\,\textsc{i} gas mass fraction ($f_{\text{gas}}=M_{\text{HI}}/(M_{\text{HI}}+M_*)$), disc effective radius ($R_e$), $\text{NUV}-r$ colour, $g-r$ colour, bulge-to-total mass ratio ($B/T$), and baryon fraction ($f_{\rm bary} = (M_{\rm gas} + M_*) / M_{\rm halo}$). In each panel, the dashed vertical lines indicate the mean value for each subpopulation. The low-$j$ deficient population (blue) is characterised by lower masses, higher gas fractions, limited sizes, and bluer colours compared to the low-$j$ excessive population (red) and equal category (grey). The three categories of galaxies exhibit similar average baryon fractions.
\label{fig:class_prop}}
\end{figure*}

Figure \ref{fig:class_prop} illustrates the distribution of these properties across different AMD categories. In each panel, the dashed vertical lines indicate the mean value for each subpopulation. Although the differences between these classes are marginal, broad trends across the populations remain discernible:
galaxies categorised as low-$j$ deficient are characterised by slightly lower stellar and gas masses but higher gas fractions ($f_{\text{gas}}$). They have smaller stellar physical sizes and tend to be bluer. Furthermore, most galaxies in this category lack a prominent bulge, resulting in a less concentrated mass distribution. Given the inherent scaling relations between these properties, it remains challenging to isolate a single intrinsic factor that uniquely correlates with the AMD shape.
Conversely, galaxies categorised as low-$j$ excessive tend to be more massive, gas-poor, physically larger, and redder. These galaxies often feature the presence of a central bulge. However, we note that this category contains only eight galaxies. Consequently, while these trends are suggestive, they should be interpreted with caution due to the limited sample size. 
The properties of galaxies in the equal category typically occupy the intermediate parameter space between the other two categories, representing a transitional population in terms of both their AMD shape and global properties. The three categories display similar baryonic fractions despite distinct AMD profiles, which indicates that different evolutionary pathways alter the detailed AMD without significantly disrupting the large-scale baryon budget. The distributions of galaxies in the $D_{\rm KS}$--galaxy property planes are presented in Appendix \ref{Appendix:B}.

\section{Discussions} \label{sec:discussions}
In Section \ref{sec:result}, we presented the AMDs of the galaxies in our sample. In addition to the previously reported low-$j$ deficit, we identified two additional populations that depart from prior results: galaxies exhibiting a low-$j$ excess and those showing no significant deviation from the predicted distributions. We introduced a signed KS distance to quantify these variations and revealed that the AMDs of galaxies correlate slightly with their global properties. This section is dedicated to exploring the potential drivers of this observed diversity and comparing our findings with previous results. Furthermore, we demonstrate that our results remain robust against different assumptions regarding dark matter AMDs and the choice of parameters used to characterise the AMDs.
\subsection{Possible explanations} \label{sec:discussion_reason}
As demonstrated in Section \ref{sec:result_prop}, galactic properties exhibit some systematic trends across different AMD categories. In this section, we discuss the potential physical mechanisms that may contribute to these characteristic AMD features, while acknowledging that their relative importance may vary significantly from one system to another. For galaxies categorised as low-$j$ deficient, their relatively low masses and consequently shallower gravitational potential likely play a role. Low-$j$ material is typically concentrated within the central regions of galaxies, where feedback is most intense. In these shallow gravitational potentials, feedback can more efficiently expel such material, leading to the observed deficit in the low-$j$ regime \citep[e.g.][]{Brook_2011,Romanowsky_2012}. Using a geometric criterion to reject low-$j$ material, \citet{Sharma_2012} showed the formation of exponential discs in 90\% of halos requires rejecting at least 40\% of the initial mass. Alternatively, a more plausible explanation for this scenario may be attributed to the galactic fountain process \citep[e.g.][]{Marinacci_2010,Marasco_2012,Armillotta_2016,Fraternali_2017}. Since the baryonic fractions of equal galaxies are comparable to those of the other two categories, the underlying mechanism is unlikely to be pure ejection, but rather a redistribution of baryons. Specifically, ejective feedback drives low-$j$ cold gas from the disc into the halo at larger radii, where it interacts and mixes with the high-$j$ hot gas reservoir. Subsequent condensation and re-accretion of this mixed gas with enhanced angular momentum effectively redistributes the AMD from low-$j$ to higher-$j$ regimes \citep{Cimatti_2019}.

Conversely, the existence of equal and low-$j$ excessive galaxies suggests that vigorous ejective feedback can play a minor role in their evolution. One possible explanation is that these galaxies largely preserve the AMD profile of their parent CGM reservoir. Alternatively, the observed AMDs may result from the combined effects of gas accretion, cooling, feedback, and other processes that regulate the baryonic budget of galaxies, which may collectively produce an AMD similar to that of the initial CGM or enhance the low-$j$ component. Since the specific angular momentum of the CGM is expected to increase with radius, gas accreted from the inner CGM, close to the disc, carries less angular momentum than the halo average and can build up the low-$j$ component in some systems.

It is important to note that since we used the observed rotation, which effectively assumes a disc-like geometry without attempting a kinematic bulge-disc decomposition, the angular momentum of the dispersion-dominated bulges is inherently overestimated. Consequently, the actual fraction of low-$j$ material in these equal and low-$j$ excessive galaxies is potentially even higher, further reinforcing the detected low-$j$ excess.

A further consideration stems from potential AMD discrepancies between dark matter and hot gas. While some studies utilising particle-based methods \citep[e.g.][]{vandenBosch_2002} found similar distributions between the two components, others employing grid-based (cell) methods \citep[e.g.][]{Chen_2003,Sharma_2005} suggested that gas may be biased towards higher $j$. However, such an inconsistency would naturally favour the formation of low-$j$ deficient galaxies. 

However, more sophisticated modelling is required to gain a deeper insight into how these distinct physical mechanisms interact to shape the resulting AMD profile. We defer this detailed investigation to a future study.

\subsection{Comparison with previous results} \label{sec:discussion1}
The discrepancy between the AMD of disc galaxies and that of their host dark matter halos has been extensively discussed in the literature. \citet{Bullock_2001} demonstrated that if the AMD of the gas accreted to form a disc strictly traces that of the dark matter, the resulting gas density profile would deviate from an exponential disc, exhibiting a central overdensity. They suggested that only AMDs with shape parameter $\mu \ge 2$ can produce surface density profiles consistent with exponential discs. However, in their simulations, such halos are totally underrepresented. 

Similarly, \citet{Sharma_2005} used an alternative functional form to fit both dark matter and gas:
\begin{equation}
\tilde\psi(j)=\frac{1}{j_d^\alpha \Gamma(\alpha)}(j)^{\alpha-1} e^{-j / j_d},
\label{equ:sharma}
\end{equation}
where $\Gamma$ is the Gamma function, $j_d=j_{\rm t o t}/\alpha$, and $\alpha$ is the shape parameter.
They found that $\alpha$ for dark matter follows roughly a log-normal distribution, with the mean and standard deviation of $log(\alpha)$ being $-0.07$ and 0.1, respectively. About 90--95\% of halos have $\alpha < 1.3$, whereas an exponential disc requires $1.3 < \alpha < 1.6$. This implies that typical halos contain an excess of low-$j$ material relative to observed discs.
Observational evidence has further corroborated this discrepancy. \citet{vandenBosch_2001} studied a sample of low-mass galaxies and found that they lacked both low- and high-$j$ material, a feature consistent with our galaxies classified as low-$j$ deficient. However, a key distinction in our work is the diversity of AMDs within our sample. Beyond the low-$j$ deficient galaxies, we identify two additional categories: equal and low-$j$ excessive.
\begin{figure*}
\centering
\includegraphics{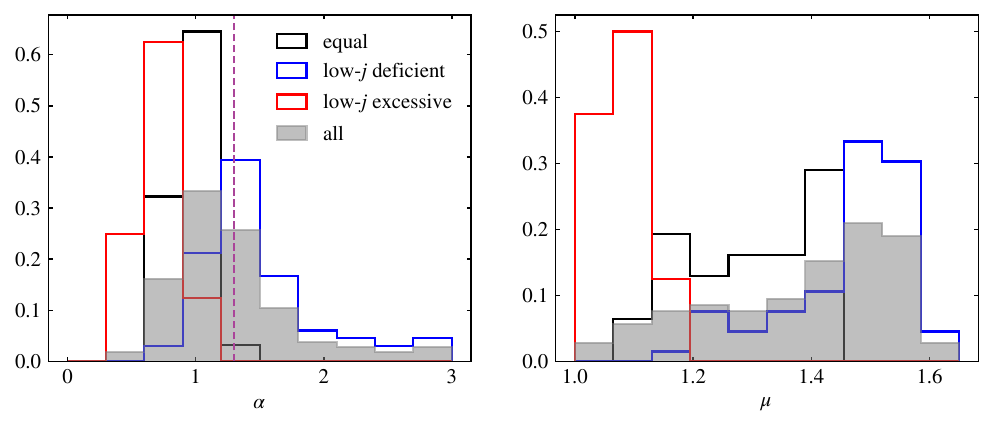}
\caption{Probability distributions of the best-fit parameters $\alpha$ (left) and $\mu$ (right) for the baryonic discs. These parameters were derived by fitting the observed baryonic AMDs with the analytical forms from \citet[][Equation \ref{equ:sharma}]{Sharma_2005} and \citet[][Equation \ref{equ:bullock}]{Bullock_2001}. The sample is divided into three categories based on their $D_{\rm KS}$: equal (black solid line), low-$j$ deficient (blue solid line), and low-$j$ excessive (red solid line). The grey shaded histograms represent the distribution of the entire sample. The vertical purple dashed line represents $\alpha=1.3$, below which most dark matter halos lie.
\label{fig:fit_curve}}
\end{figure*}

We further compared the baryonic and dark matter AMDs by fitting the baryonic AMDs with Equations \ref{equ:bullock} and \ref{equ:sharma}, with the resulting parameter distributions summarised in Figure \ref{fig:fit_curve}. The median, mean, and standard deviation of the distributions are shown in Table \ref{tab:param_stats}. Our analysis reveals 
that for the \citet{Sharma_2005} profile, most low-$j$ excessive and equal discs exhibit $\alpha < 1.3$, consistent with the typical values found for dark matter halos. In contrast, low-$j$ deficient galaxies predominantly fall within the $1.3 < \alpha < 1.6$ range required for exponential discs. This is also supported by Figure \ref{fig:class_prop}, where the stellar bulge fractions of low-$j$ deficient galaxies are lower than those of the other two classes.
Regarding the \citet{Bullock_2001} profile, although low-$j$ deficient discs exhibit systematically higher $\mu$ values than the other two classes, they remain below the $\mu > 2$ threshold proposed by \citet{Bullock_2001} for producing exponential discs. We attribute this discrepancy to the inherent limitations of the \citet{Bullock_2001} profile in describing real discs, particularly its inability to capture the dip at low $j$ observed in many low-$j$ deficient galaxies, as well as the fact that their analysis only considered a flat rotation curve and neglected the rising part. Nevertheless, our results align well with \citet{Sharma_2005} and the distributions of different galaxies agree with their definitions.

\subsection{Impact of dark matter profile assumptions} \label{sec:discussion2}
To evaluate the robustness of our classification scheme to the assumed dark matter AMD, we considered alternative dark matter profiles. The functional form proposed by \citet{Sharma_2005}, as shown in Equation \ref{equ:sharma}, is more flexible to describe the shape of the AMD, particularly accounting for the dip observed at low $j$.
\begin{table}[htbp]
\caption{Statistical properties of best-fit parameters $\alpha$ and $\mu$.}
\label{tab:param_stats}
\centering
\resizebox{\columnwidth}{!}{
\begin{tabular}{lccccc}
\hline\hline
Subsample & Mean & Std. Dev. & Median & 16th & 84th \\
\hline
\multicolumn{6}{l}{\textbf{Parameter $\alpha$}} \\
Equal             & 0.97 & 0.14 & 1.00 & 0.84 & 1.11 \\
Low-$j$ deficient & 1.55 & 0.64 & 1.38 & 1.10 & 1.97 \\
Low-$j$ excessive & 0.68 & 0.13 & 0.67 & 0.60 & 0.73 \\
All               & 1.32 & 0.60 & 1.19 & 0.88 & 1.65 \\
\hline
\multicolumn{6}{l}{\textbf{Parameter $\mu$}} \\
Equal             & 1.29 & 0.10 & 1.30 & 1.17 & 1.40 \\
Low-$j$ deficient & 1.46 & 0.10 & 1.49 & 1.36 & 1.56 \\
Low-$j$ excessive & 1.08 & 0.04 & 1.07 & 1.05 & 1.09 \\
All               & 1.38 & 0.15 & 1.43 & 1.20 & 1.53 \\
\hline
\end{tabular}
}
\tablefoot{This table summarises the mean, standard deviation, median, and 16th/84th percentiles of the best-fit parameters $\alpha$ and $\mu$ for the three sub-categories and the entire galaxy sample, corresponding to the distributions shown in Figure~\ref{fig:fit_curve}. The parameters were derived by fitting Equations \ref{equ:bullock} and \ref{equ:sharma}.}
\end{table}

In this framework, $\alpha = 1$ marks the transition from a distribution that diverges at $j \to 0$ ($\alpha < 1$) to one that dips to zero ($\alpha > 1$) (see Figure 16 in \citet{Sharma_2005}). Dark matter halos in \citet{Sharma_2005} yield a mean $\alpha$ value of 0.85 and the majority of halos are distributed below $\alpha = 1.3$.
Unlike the \citet{Bullock_2001} profile, which has a high-$j$ truncation, the profile derived by \citet{Sharma_2005} using different methods features a smoother and more extended profile. Nevertheless, the dark matter AMD in \citet{Sharma_2005} has a mean $\mu$ value of 1.24, which is consistent with the findings of \citet{Bullock_2001}.
When adopting \citet{Sharma_2005} profile with $\alpha$=0.85, we find that our classification is minimally affected, with only a single galaxy transitioning from the low-$j$ excessive category to the equal class. Furthermore, we performed systematic tests by varying $\alpha$ between $0.8$ and $1.2$ for the host halos. While varying $\alpha$ leads to minor shifts in the number of galaxies within each category, the overall distribution of galaxy properties across different classes remains statistically consistent. These results confirm that our findings are robust against uncertainties in the underlying dark matter halo AMD.

\section{Conclusions} \label{sec:summary}

In the standard paradigm of galaxy formation, protogalactic baryons and dark matter are expected to acquire identical initial specific angular momentum and AMDs via tidal torques. Baryons in galactic discs are found to retain the bulk of protogalactic specific angular momentum. Under the assumption of detailed angular momentum conservation, where discs form through non-selective gas accretion from the CGM, the AMD of a galactic disc is expected to mirror that of its host halo. Consequently, comparing observed AMDs with theoretical predictions provides an effective means to place observational constraints on disc formation models and identify potential physical mechanisms driving galactic evolution.
Using a sample of 105 disc galaxies from the SPARC database, we performed a comprehensive analysis of disc AMDs and their relations with galaxy properties. We validated our method using a subsample of CALIFA galaxies. In contrast to earlier studies, which mainly focused on low-mass systems and found a low-$j$ deficit, our sample spans a broader mass range and reveals diversity in AMD shapes. Our primary conclusions are summarised as follows:
\begin{enumerate}
\item Disc AMDs exhibit three distinct characteristic shapes. While a subset of galaxies displays a mass deficit at low $j$ relative to dark matter predictions, which is consistent with previous findings, we identify a substantial population whose AMDs closely trace the dark matter profiles. Furthermore, we find a small number of galaxies that exhibit a low-$j$ surplus. Notably, the gaseous component is more prone to a low-$j$ deficit, whereas the stellar component tends to align more closely with the dark matter profile or exhibit a low-$j$ excess.

\item We employed the K-S distance $D_{\mathrm{KS}}$ to quantify the deviation of cumulative disc AMDs from those of dark matter and further categorize galaxies based on whether the disc exhibits a low-$j$ surplus or deficit. Our sample was categorized into equal (31 galaxies), low-$j$ deficient (66 galaxies), and low-$j$ excessive (eight galaxies). 
When modelled with the \citet{Sharma_2005} profile, these categories yield average $\alpha$ values of 0.97, 1.55, and 0.68, respectively, reinforcing our classification. Fits using the \citet{Bullock_2001} profile show similar trends in $\mu$. 

\item We find that AMD types correlate slightly with galaxy properties. Low-$j$ deficient galaxies tend to have lower stellar masses ($M_*$), higher gas fractions ($f_{\text{gas}}$), and bluer colours. Conversely, equal and low-$j$ excessive galaxies are characterised by higher $M_*$, lower $f_{\text{gas}}$, and redder colours, with some exhibiting stellar bulges. The three galaxy types exhibit comparable baryon fractions, suggesting underlying self-regulation mechanisms in galaxy evolution. These trends remain robust against variations in the assumed dark matter halo profile and the chosen parameter to describe the deviation.

\end{enumerate}
The AMD of baryonic discs is therefore not universal.
This diversity suggests that galaxies undergo diverse evolutionary pathways characterised by varying effects in distributing angular momentum.
The low-$j$ deficit suggests that low angular momentum material is either removed by stellar feedback or, more likely, redistributed via galactic fountains. In the latter case, ejective feedback expels cold disc gas into the halo at larger radii, where it interacts and mixes with the high-$j$ hot gas reservoir and subsequently re-accretes onto the disc with increased angular momentum. On the other hand, the presence of equal and low-$j$ excessive systems suggests that ejective feedback plays a less prominent role than in low-$j$ deficient galaxies, while the accretion of low-$j$ gas from the inner circumgalactic medium may be more important. Overall, disc AMDs are likely shaped by the interplay between feedback and accretion, whose relative importance varies with galaxy mass.
Establishing the precise contributions of specific physical processes to the observed AMD categories remains an important objective for future theoretical studies.

\begin{acknowledgements}
      We thank the anonymous referee for their careful reading of the manuscript and constructive comments, which helped us improve the paper.
      This work has received funding from the European Research Council (ERC) under the Horizon Europe research and innovation programme (Acronym: FLOWS, Grant number: 101096087).
      JC acknowledges the support from the China Scholarship Council (CSC). PEMP acknowledges funding by the Dutch Research Council (NWO) through the Veni Fellowship VI.Veni.222.364. PEMP is funded by the Research Foundation – Flanders (FWO) through the Fellowship 1219527N.

      This research has made use of the NASA/IPAC Extragalactic Database (NED), which is operated by the Jet Propulsion Laboratory, California Institute of Technology, under contract with the National Aeronautics and Space Administration.
      We have used extensively Astrophysics Data System (ADS) services, as well as the Python packages NumPy \citep{numpy}, Matplotlib \citep{matplotlib}, SciPy \citep{scipy}, and Astropy \citep{astropy}, for which we are thankful.
\end{acknowledgements}

\FloatBarrier 
\bibliographystyle{aa} 
\bibliography{amd}

\begin{appendix}
\onecolumn

\section{Correlation between $D_{\rm KS}$ and galaxy properties}\label{Appendix:B}
\begin{figure*}[ht]
\centering
\includegraphics{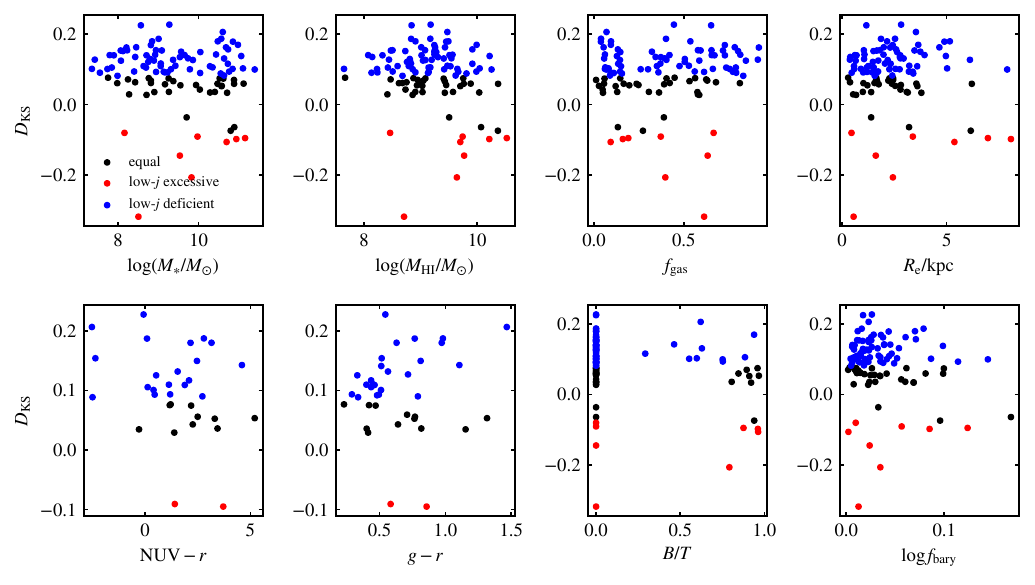}
\caption{The distributions of $D_{\rm KS}$ as a function of stellar mass, H\,\textsc{i} mass, gas fraction, disc effective radius, NUV$-r$ colour, $g-r$ colour, bulge-to-total stellar mass ratio, and baryon fraction. Galaxies classified as equal, low-$j$ deficient, and low-$j$ excessive are depicted by black, blue, and red dots, respectively.
\label{fig:2d_prop}}
\end{figure*}

\begin{table*}[htbp]
    \centering
    \caption{Spearman rank correlation coefficients ($\rho$) and corresponding $p$-values between $D_{\mathrm{KS}}$ and various galaxy properties for the total sample.}
    \label{tab:spearman_corr}
    \begin{tabular}{lcccccccc}
        \hline\hline
        Property & $\log(M_{\ast}/M_{\odot})$ & $\log(M_{\mathrm{HI}}/M_{\odot})$ & $f_{\mathrm{gas}}$ & $R_{\mathrm{e}}/\mathrm{kpc}$ & $\mathrm{NUV}-r$ & $g-r$ & $B/T$ & $\log f_{\mathrm{bary}}$ \\ 
        \hline
        Spearman $\rho$ & $-0.1586$ & $-0.1393$ & $0.1119$ & $0.0344$ & $-0.2724$ & $0.1076$ & $-0.2464$ & $-0.0671$ \\
        $p$-value       & $1.06\times10^{-1}$ & $1.57\times10^{-1}$ & $2.56\times10^{-1}$ & $7.28\times10^{-1}$ & $1.32\times10^{-1}$ & $5.20\times10^{-1}$ & $1.13\times10^{-2}$ & $4.97\times10^{-1}$ \\
        \hline
    \end{tabular}
    \tablefoot{Spearman rank correlation coefficients (ρ) and p-values between $D_{\rm KS}$ and stellar mass, H\,\textsc{i} mass, gas fraction, disc effective radius, NUV$-r$ colour, $g-r$ colour, bulge-to-total stellar mass ratio, and baryon fraction. }
\end{table*}

To further quantify the trends between the AMD categories and global galaxy properties discussed in Section \ref{sec:result_prop}, we examined the relation between the signed KS distance $D_{\rm KS}$ and each galaxy property individually. Figure \ref{fig:2d_prop} shows the two-dimensional distributions of $D_{\rm KS}$ as a function of galaxy properties shown in Figure \ref{fig:class_prop}. The Spearman rank-order correlation coefficients, together with their associated significance levels, are listed in Table \ref{tab:spearman_corr}.

Overall, the trends are broadly consistent with those inferred in Section \ref{sec:result_prop}, with $D_{\rm KS}$ showing weak associations with several global galaxy properties. The correlations with galaxy mass and gas content are somewhat more pronounced: $D_{\rm KS}$ tends to decrease with increasing stellar mass and H\,\textsc{i} mass, while increasing with gas fraction. We also find a correlation with the bulge-to-total ratio, whereas $D_{\rm KS}$ shows little dependence on disc size or baryon fraction. The relation with galaxy colour is more difficult to assess robustly because colour information is not available for the full sample.

\section{Comparison between different parameters} \label{sec:discussion3}

\begin{figure*}[ht]
\centering
\includegraphics{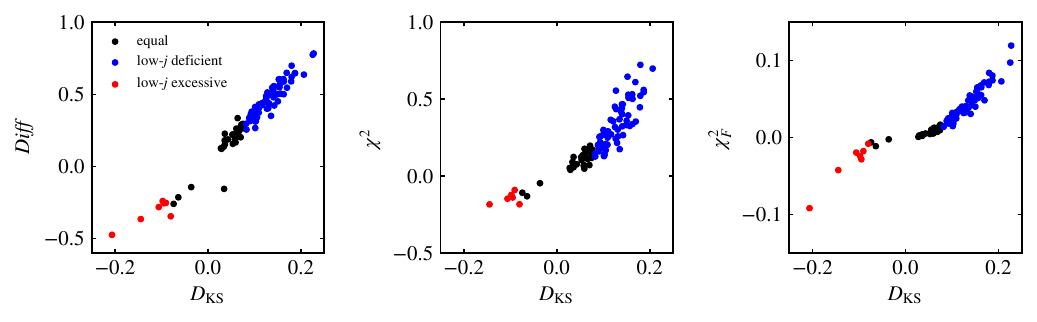}
\caption{Comparison of various deviation parameters ($\mathit{Diff}$, $\chi^2$, and $\chi^2_F$) with the K-S distance $D_\mathrm{KS}$. These parameters, which quantify the discrepancy between the disc and dark matter AMDs, are defined in Equations \ref{equ:diff}, \ref{equ:chi2}, \ref{equ:cumu_chi2} and \ref{equ:ks}, respectively. The galaxy sample is categorized into three groups based on $D_\mathrm{KS}$: low-$j$ deficient (blue points), low-$j$ excessive (red points), and equal (black points). Despite their differing definitions, all three parameters exhibit a clear positive correlation with the KS distance.
\label{fig:compare_para}}
\end{figure*}

In Section \ref{sec:parameterize}, we employed the K-S distance to evaluate whether the disc and dark matter AMDs originate from the same underlying distribution by quantifying the maximum vertical distance between their cumulative distributions, defined by Equation \ref{equ:ks}. 

To check whether different parameterisations affect our results, we further explored alternative parameters to quantify the variance between these distributions.
One such approach involves calculating the integrated difference between the two distributions, which provides the most intuitive representation of their overall deviation:
\begin{equation}
|\mathit{D i f f}|=\int\left|\tilde\psi_{\rm D M}-\tilde\psi_{\rm d}\right| d j.
\label{equ:diff}
\end{equation}
To distinguish between mass concentrations in the low- versus high-$j$ regimes, we assigned a sign to this deviation following the methodology described in Section \ref{sec:parameterize}. This sign is determined by the relative value of the specific angular momentum at which the AMDs reach the 50\% cumulative mass fraction.
Furthermore, we considered a $\chi^2$ analysis on both the differential and cumulative AMDs:
\begin{equation}
\left|\chi^2\right|=\int \frac{\left(\tilde\psi_{\rm D M}-\tilde\psi_{\rm d}\right)^2}{\tilde\psi_{\rm D M}} d j,
\label{equ:chi2}
\end{equation}
\begin{equation}
\left|\chi_{F}^2\right|=\int \frac{\left(F(\tilde\psi_{\rm D M})-F(\tilde\psi_\mathrm{d})\right)^2}{F(\tilde\psi_{\rm D M})} d j.
\label{equ:cumu_chi2}
\end{equation}

As shown in Figure \ref{fig:compare_para}, these four independent methods yield highly consistent results. The K-S distance exhibits a strong positive correlation with both the integrated difference and the $\chi^2$ values. This consistency validates the effectiveness of our classification scheme in capturing the differences between baryonic disc and dark matter AMDs.

\end{appendix}

\end{CJK*}
\end{document}